\documentclass[10pt,aps,prb,twocolumn,amsmath,amssymb,superscriptaddress,nobibnotes]{revtex4-1}
\usepackage{amsmath}
\usepackage{graphicx}
\usepackage{color}
\usepackage{multirow}
\usepackage[caption = false]{subfig}
\usepackage{array}[=2016-10-06]
\usepackage{threeparttable}
\usepackage[version=4]{mhchem}
\usepackage{mathtools}
\usepackage{siunitx}
\usepackage{centernot}
\usepackage{tikz}
\tikzset{font={\fontsize{11pt}{12}\selectfont}}
\usetikzlibrary{shapes,arrows}
\makeatletter

\renewcommand*{\p@subsection}{}

\renewcommand*{\p@subsubsection}{}
\makeatother

\usepackage{hyperref}
\hypersetup{
	linkcolor=blue,
	citecolor=blue,
	urlcolor=blue,
}

\newcommand{\ket}[1]{|#1\rangle}

\newcommand{\inner}[2]{\langle#1|#2\rangle}

\newcommand{\expecth}[3]{\langle#1|#2|#3\rangle}

\begin{document}
\title{Scaling up auxiliary field quantum Monte Carlo based on coupled cluster trial wave functions}

\author{Ankit Mahajan}
\email{ankitmahajan76@gmail.com}
\affiliation{Department of Chemistry, Columbia University, New York, NY 10027, USA}
\affiliation{Center for Computational Quantum Physics, Flatiron Institute, New York, New York 10010, USA}
\affiliation{Initiative for Computational Catalysis, Flatiron Institute, New York, New York 10010, USA}

\author{Benjamin X. Shi}
\affiliation{Initiative for Computational Catalysis, Flatiron Institute, New York, New York 10010, USA}

\author{Sandeep Sharma}
\affiliation{Department of Chemistry, California Institute of Technology, Pasadena, California 91125, USA}
\affiliation{Marcus Center for Theoretical Chemistry, Pasadena, CA 91125, USA}

\author{David R. Reichman}
\affiliation{Department of Chemistry, Columbia University, New York, NY 10027, USA}

\author{Shiwei Zhang}
\affiliation{Center for Computational Quantum Physics, Flatiron Institute, New York, New York 10010, USA}

\begin{abstract}
We present a set of techniques to improve the performance of auxiliary field quantum Monte Carlo (AFQMC) for large molecular systems using trial states derived from coupled cluster singles and doubles (CCSD).
By compressing the doubles amplitudes, we reduce the computational cost scaling from $\mathcal{O}(N^5)$ to $\mathcal{O}(N^4)$ per sample, where \(N\) is the system size.
Sampling the local energy contributions further reduces the computational cost, particularly for larger basis sets.
Together, compression and sampling yield speedups approaching an order of magnitude and substantially reduce memory requirements.
We also mitigate size-extensivity errors by combining a configuration interaction singles and doubles guiding wave function with a recently proposed perturbative energy estimator, making the approach more suitable for large systems.
We demonstrate the accuracy of this black-box approach on the W4-17 thermochemical benchmark set, obtaining a root mean square error of 0.48 kcal/mol in atomization energies.
We also characterize the empirical computational scaling using polyene dimers.
Finally, we calculate the energy difference between two \ce{C60} isomers in a triple-\(\zeta\) basis, correlating 240 electrons in 1740 orbitals, to demonstrate the scalability of our approach.

\end{abstract}
\maketitle

\section{Introduction}
Auxiliary field quantum Monte Carlo (AFQMC)\cite{zhang1995constrained,zhang1997constrained,zhang2003quantum} has emerged as a powerful method for calculating ground-state properties of \textit{ab initio} Hamiltonians.\cite{motta2018ab,lee2022twenty,sukurma2023benchmark,shee2018phaseless}
One of its key advantages is the flexibility in choosing the trial wave function, which controls the phaseless constraint and provides a route to improving accuracy.
The most commonly used trial states are single Slater determinants obtained from Hartree-Fock (HF) or density functional theory calculations.
For weakly to moderately correlated main-group systems, AFQMC with such trial states generally achieves an accuracy much better than coupled cluster singles and doubles (CCSD),\cite{bartlett2007coupled} but generally less accurate than CCSD with perturbative triples [CCSD(T)].\cite{lee2022twenty}
Its nonperturbative treatment of correlation can also be advantageous in bond breaking problems, where single determinant AFQMC has been shown to outperform CCSD(T).\cite{al2007bond,lee2022twenty,danilov2025capturing}
These trial states are also the least computationally demanding, with a conventional cost scaling of \(O(N^4)\) per sample, where \(N\) denotes system size.
Low rank and local correlation approximations further reduce the computational cost (and in principle the scaling to \(O(N^3)\)) and memory requirements, extending the accessible system and basis set sizes.\cite{motta2019efficient,weber2022localized,kurian2023toward,malone2018overcoming,zhang2026ab}
In addition, AFQMC is size extensive when the trial state is size extensive,
making it attractive for extended systems.\cite{lee2022twenty}

Multideterminant trial wave functions constructed in active spaces have also been used in AFQMC calculations.\cite{shee2018phaseless,williams2020direct,mahajan2022selected,huang2024gpu,vuong2026evaluating}
While these trial states can improve accuracy, they are not as scalable.
Furthermore, they may require careful selection of the active space and determinants, and are thus less black box than, for example, single determinant trial wave functions.

A more black box approach to improving AFQMC accuracy was recently proposed using configuration interaction singles and doubles (CISD) trial states constructed from CCSD amplitudes.
This approach, denoted AFQMC/CISD, generally achieved higher accuracy than CCSD(T) in benchmarks of small molecular systems containing both main group and transition metal elements.\cite{mahajan2025beyond}
These benchmarks were limited to systems containing a few hundred basis functions, in part because of the \(O(N^5)\) per sample cost associated with these trial states.
The cost of generating the CCSD amplitudes can also be significant.

Truncating the CCSD wave function at the singles and doubles excitation level breaks its product structure and leads to size consistency errors in AFQMC/CISD.
Although these errors were relatively small for the systems studied previously,\cite{mahajan2025beyond} they may limit applications to larger or extended systems.
Some of the coauthors recently proposed an approach based on a perturbative expansion of the CCSD energy estimator.\cite{zhang2026size}
Combined with an HF guiding state, this formulation restores size extensivity,
but it is less accurate than AFQMC/CISD for some transition metal systems.

In this work, we present a set of techniques to improve the performance and applicability of AFQMC with CCSD-based trial states for larger systems.
We reduce the computational cost through two main strategies: (1) compressing the doubles amplitudes to reduce the per sample cost scaling from \(O(N^5)\) to \(O(N^4)\) when the retained rank grows linearly with system size, and (2) sampling local energy contributions to further reduce the computational cost, with increasingly larger savings as the basis set size grows.
We also mitigate size consistency errors by combining a CISD guiding wave function with the perturbative CCSD energy estimator. Improvements in the implementation, including parallelization over multiple GPUs, enable calculations with nearly 2000 basis functions.

The paper is organized as follows.
In Sec.~\ref{sec:methods}, we describe the methodological developments.
Section~\ref{sec:illustrative_examples} presents the computational setup and illustrative tests of size extensivity, computational scaling, and compression.
In Sec.~\ref{sec:results}, we report results for the W4-17 benchmark set and \ce{C60} isomers.
Finally, Sec.~\ref{sec:conclusion} provides a summary and outlook.

\section{Methods}\label{sec:methods}
\begin{table}[t]
   \begin{tabular}{cl}
   \hline
   Symbol & Meaning\tabularnewline
   \hline
   $N$ & number of electrons\tabularnewline
   $M$ & number of basis functions\tabularnewline
   $X$ & number of Cholesky vectors\tabularnewline
   $p,q,\dots$ & general orbital indices\tabularnewline
   $i,j,\dots$ & occupied orbital indices\tabularnewline
   $a,b,\dots$ & virtual orbital indices\tabularnewline
   $\mu,\nu,\dots$ & walker indices\tabularnewline
   \hline
   \end{tabular}
   \caption{Glossary of the notation used in this article.}\label{tab:symbols}
\end{table}

\subsection{Brief review of AFQMC}
For a detailed exposition of AFQMC, we refer the reader to Refs.~\citenum{motta2018ab,lee2022twenty}.
Here, we provide a brief overview relevant to this work.
Omitting additive scalar terms for simplicity, we write the electronic Hamiltonian as
\begin{equation}
   H = \sum_{pq} h_{pq}a_p^{\dagger}a_q + \frac{1}{2}\sum_{\gamma}\left(\sum_{pq}L^{\gamma}_{pq}a_p^{\dagger}a_q\right)^2,\label{eq:ham}
\end{equation}
where \(h_{pq}\) are one electron integrals modified by the correction associated with writing the interaction as a sum of squares, and \(L^{\gamma}_{pq}\) are Cholesky factors of the two electron integrals in an orthonormal orbital basis.
The operators \(a_p^{\dagger}\) and \(a_p\) create and annihilate electrons, respectively.
We use spin orbitals and suppress explicit spin indices for simplicity. The implementation supports both spin restricted and unrestricted representations.

We denote the number of electrons by \(N\), the number of orbitals by \(M\), and the number of Cholesky vectors by \(X\), as summarized in Table~\ref{tab:symbols}.
In cost estimates that distinguish between these quantities, we assume \(X > M \gg N\).
Otherwise, \(N\) serves as a proxy for system size.

The ground state is obtained up to normalization by projecting an initial state \(\ket{\phi_0}\), usually an HF determinant, in imaginary time as
\begin{equation}
   e^{-\tau H}\ket{\phi_0}
   \xrightarrow{\tau\rightarrow\infty}\ket{\Psi_0},
\end{equation}
where \(\tau\) is the imaginary time and \(\ket{\Psi_0}\) is the ground state, assuming \(\inner{\phi_0}{\Psi_0}\neq 0\).
In AFQMC, the propagator is sampled using auxiliary fields, and the projected state is represented statistically as a weighted ensemble of nonorthogonal Slater determinants.
With importance sampling, this representation takes the form
\begin{equation}
   \ket{\psi_{\textrm{AF}}} = \sum_\mu w_\mu \frac{\ket{\phi_\mu}}{\inner{\psi_G}{\phi_\mu}},
\end{equation}
where \(w_\mu\) are walker weights, \(\ket{\phi_\mu}\) are walker determinants, and \(\ket{\psi_G}\) is the guiding trial state.
The phaseless approximation controls the sign or phase problem during propagation, but introduces a bias that depends on the guiding state.\cite{zhang2003quantum}

We focus on the following quantities involving the guiding state and a walker \(\ket{\phi}\): the overlap, \(\inner{\psi_G}{\phi}\), and the mixed one body expectations entering the force bias,
\begin{equation}
   v_{\gamma} = \sum_{pq}L^{\gamma}_{pq}\frac{\expecth{\psi_G}{a_p^{\dagger}a_q}{\phi}}{\inner{\psi_G}{\phi}},
\end{equation}
used for importance sampling in AFQMC. The energy of the AFQMC state is usually measured using the guiding state mixed estimator, but here we allow for a different trial state \(\ket{\psi_T}\) in the energy evaluation,
\begin{equation}
   \langle E \rangle = \frac{\langle\psi_T|H|\psi_{\textrm{AF}}\rangle}{\langle\psi_T|\psi_{\textrm{AF}}\rangle}.
\end{equation}
Energy evaluation has the highest asymptotic cost for the CCSD-based trial states considered here and often dominates the total runtime.
The force bias has a lower asymptotic cost, but its more frequent evaluation can also contribute significantly.
Below, we describe strategies to evaluate these quantities efficiently.

\subsection{CCSD trial states}
The CCSD wave function is given by
\begin{equation}
   \ket{\psi_{\mathrm{CCSD}}} = e^{T_1+T_2}\ket{\phi_0},
\end{equation}
where
\begin{align}
   T_1 &= \sum_{ia} \tau_i^a a_a^\dagger a_i, \\
   T_2 &= \frac{1}{2} \sum_{ijab} \tau_{ij}^{ab} a_a^\dagger a_b^\dagger a_j a_i,
\end{align}
and \(\ket{\phi_0}\) is the reference determinant.
Exact deterministic evaluation of the overlap with a general walker determinant is exponentially costly, making the full CCSD state impractical for direct use in AFQMC.
Stochastic evaluation provides an alternative,\cite{xiao2025implementing,zhang2026size} but is not pursued here.
We instead consider two approaches:

\begin{itemize}
  \item We truncate the CCSD wave function to a CISD expansion,
 \begin{equation}
   \begin{split}
       \ket{\psi_{\mathrm{CISD}}}
       &= \biggl(1 + \sum_{ia} c_i^a a_a^\dagger a_i \\
       &\quad + \frac{1}{2} \sum_{ijab} c_{ij}^{ab} a_a^\dagger a_b^\dagger a_j a_i \biggr) \ket{\phi_0},
   \end{split}
\end{equation}
with
 \begin{equation}
   \begin{split}
      c_i^a &= \tau_i^a,\\
      c_{ij}^{ab} &= \tau_{ij}^{ab} + \tau_i^a \tau_j^b.
   \end{split}
\end{equation}
In AFQMC/CISD, this state is used both to guide propagation and to evaluate the mixed energy.\cite{mahajan2025beyond}
\item Following Ref.~\citenum{zhang2026size}, we expand the mixed energy estimator constructed from the full CCSD trial state to first order in \(T_2^{\dagger}\), retaining singles to all orders.
Recall \(T=T_1+T_2\) and let \(\ket{\tilde{\phi}_0}=e^{T_1}\ket{\phi_0}\), which is a Slater determinant. We can write:
 \begin{equation}
   \begin{split}
      \langle E \rangle &= \frac{\langle\phi_0|e^{T^{\dagger}}H|\psi_{\textrm{AF}}\rangle}{\langle\phi_0|e^{T^{\dagger}}|\psi_{\textrm{AF}}\rangle}\approx E^{[0]} + E^{[1]},\\
      E^{[0]} &= \frac{\langle\tilde{\phi}_0|H|\psi_{\textrm{AF}}\rangle}{\langle\tilde{\phi}_0|\psi_{\textrm{AF}}\rangle},\\
      E^{[1]} &= \frac{\langle\tilde{\phi}_0|T_2^{\dagger}H|\psi_{\textrm{AF}}\rangle}{\langle\tilde{\phi}_0|\psi_{\textrm{AF}}\rangle} - E^{[0]}\frac{\langle\tilde{\phi}_0|T_2^{\dagger}|\psi_{\textrm{AF}}\rangle}{\langle\tilde{\phi}_0|\psi_{\textrm{AF}}\rangle}.
   \end{split}\label{eq:afqmc_ptccsd}
\end{equation}
We refer to this approach as AFQMC/PTCCSD.
The original formulation, where this estimator was referred to as AFQMC/PT2CCSD, used an HF guide for importance sampling and the phaseless constraint.
Here, we use a CISD guide unless stated otherwise.
\end{itemize}

For both approaches, a large part of the computational cost comes from contractions involving the doubles amplitudes.
Below, we describe strategies to reduce this cost and enable calculations on larger systems.

\subsubsection{Compression of Coupled Cluster Amplitudes}
\begin{figure}[t]
  \centering
  \includegraphics[width=\columnwidth]{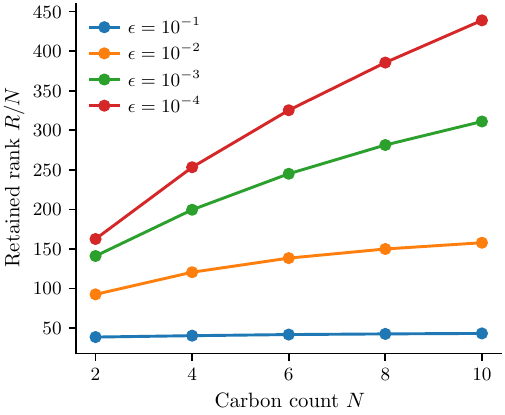}
  \caption{Retained rank per carbon atom, \(R/N\), for the \(K\) matrix (Eq.~\ref{eq:t2_eig}) in all-trans alkanes, \(\mathrm{C}_{N}\mathrm{H}_{2N+2}\), with \(N=2,4,6,8,10\). Here, \(N\) denotes the number of carbon atoms. The spectra are calculated for RCCSD/cc-pVDZ amplitudes with frozen carbon \(1s\) orbitals. The legend gives the relative discarded Frobenius norm tolerance \(\epsilon\).}
  \label{fig:eigenmodes}
\end{figure}

\begin{figure*}[t]
  \centering
  \includegraphics[width=\textwidth]{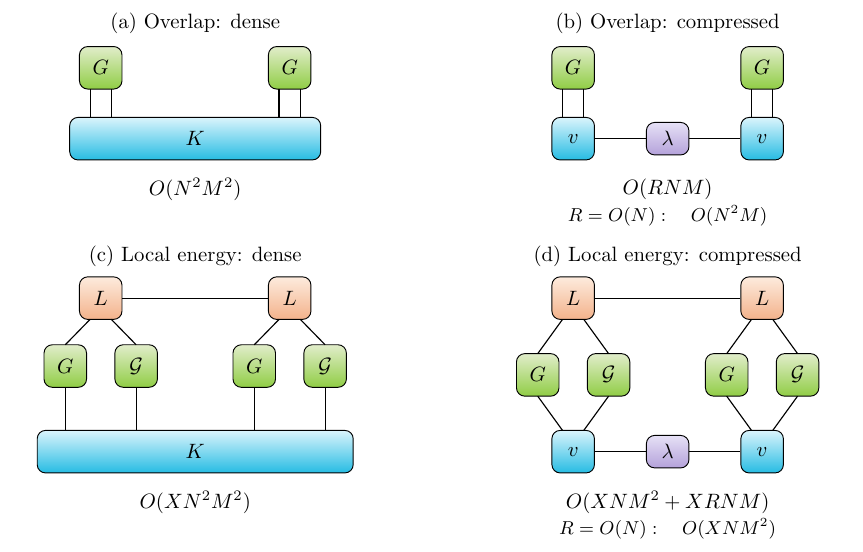}
  \caption{Tensor contractions for the doubles contribution to the overlap in Eq.~\ref{eq:quadratic_form_overlap} (a,b) and a leading two body local energy term
  of Eq.~\ref{eq:quadratic_form_energy}
  (c,d), in dense and compressed forms. The kernel \(K\) is factorized as shown in Eq.~\ref{eq:t2_eig}. Computational costs are shown below each diagram.}
  \label{fig:tensors}
\end{figure*}

For the real trial amplitudes considered here, the overlap of a CISD trial state with a walker is
\begin{equation}
  \frac{\inner{\psi_{\mathrm{CISD}}}{\phi}}{\inner{\phi_0}{\phi}} = 1 + \sum_{ia} c_i^a G_a^i + \frac{1}{2} \sum_{ijab} c_{ij}^{ab} (G^i_a G^j_b - G^i_b G^j_a),
  \label{eq:overlap}
\end{equation}
where the mixed one body density matrix is
\begin{equation}
  G^p_q = \frac{\expecth{\phi_0}{a_p^{\dagger} a_q}{\phi}}{\inner{\phi_0}{\phi}} = \left[U(V^{\dagger}U)^{-1}V^{\dagger}\right]_{p}^{q},
\end{equation}
and \(U\) and \(V\) are the \(M\times N\) coefficient matrices of the walker and reference determinant, respectively. We rearrange the doubles term as
\begin{equation}
    \begin{split}
      O_2 &= \frac{1}{2} \sum_{ijab} c^{ab}_{ij} (G^i_a G^j_b - G^i_b G^j_a) \\
      &= \frac{1}{2} \sum_{ijab} \left(K^{ab}_{ij} G^i_a G^j_b + \tau_i^a\tau_j^b (G^i_a G^j_b - G^i_b G^j_a)\right),\\
    \end{split}
\end{equation}
where the matrix \(K\) is constructed from the doubles amplitudes as
\begin{equation}
  K^{ab}_{ij} = \tau_{ij}^{ab} - \tau_{ij}^{ba}.
\end{equation}
Dense evaluation of the connected doubles term costs \(O(N^2M^2)\) and the singles product term can be evaluated in \(O(N^2M)\) time. To reduce this cost, we diagonalize the matrix \(K\)
\begin{equation}
    K^{ab}_{ij} = \sum_{r}\lambda_r v[r]^{a}_{i} v[r]^{b}_{j}. \label{eq:t2_eig}
\end{equation}

In the composite indices \((i,a)\) and \((j,b)\), \(K\) is a real symmetric matrix of dimension \(N(M-N)\). In real systems, the number of significant modes is much smaller.
To motivate this, consider identical, noninteracting fragments described in localized orbitals.
The connected doubles amplitudes are then nonzero only within individual fragments, so \(K\) is block diagonal and its rank grows linearly with the number of fragments.
This limit motivates the expectation of linear growth of the retained rank in gapped systems at fixed basis quality and compression tolerance.
Low rank representations of the doubles amplitudes have also been used to develop global rank reduced coupled cluster methods.\cite{parrish2019rank,lesiuk2022quintic}

We order the eigenvalues by decreasing magnitude, \(|\lambda_1|\geq|\lambda_2|\geq\cdots\), and retain the smallest number of modes \(R\) satisfying
\begin{equation}
   \frac{\lVert K_R - K\rVert^2_F}{\lVert K\rVert^2_F} = \frac{\sum_{r>R} \lambda_r^2}{\sum_{r} \lambda_r^2} < \epsilon^2,
\end{equation}
where \(K_R\) is reconstructed from the first \(R\) eigenmodes and \(\lVert\cdot\rVert_F\) is the Frobenius norm. This criterion controls the discarded norm, its effect on AFQMC energies is tested below. Fig.~\ref{fig:eigenmodes} shows the retained rank per carbon atom for alkane chains using restricted CCSD amplitudes. At \(\epsilon=0.1\), we find a nearly linear growth of the significant ranks with system size. Tighter tolerances show a stronger size dependence tending towards the full rank quadratic scaling as \(\epsilon\) decreases.

Substituting the decomposition gives the connected doubles contribution to the overlap as the quadratic form
\begin{equation}
   \begin{split}
      \frac{1}{2} \sum_{ijab} K^{ab}_{ij} G^i_a G^j_b \approx \frac{1}{2}\sum_{r=1}^{R} \lambda_r \left(\sum_{ia} v[r]^a_iG^i_a\right)^2.\label{eq:quadratic_form_overlap}
   \end{split}
\end{equation}

This term now costs \(O(RNM)\). Thus, the overlap costs \(O(RNM+N^2M)\), which reduces to \(O(N^2M)\) when \(R=O(N)\).

The same quadratic form appears in a leading two body contribution to the local energy, given by
\begin{equation}
  \sum_{\gamma}\left[\frac{1}{2}\sum_{ijab}K_{ij}^{ab}\left(B^{\gamma}\right)^i_a\left(B^{\gamma}\right)^j_b\right], \label{eq:quadratic_form_energy}
\end{equation}
with
\begin{equation}
\left(B^{\gamma}\right)^i_a = \sum_{pq}\mathcal{G}^p_aL^{\gamma}_{pq}\left(G^T\right)^q_i.
\end{equation}
Here \(\mathcal G_a^q=G_a^q-\delta_a^q\). Forming the \(B^{\gamma}\) intermediates costs \(O(XNM^2)\), and contracting them with the retained modes costs \(O(XRNM)\).
Therefore, the leading per sample cost of energy evaluation decreases from \(O(XN^2M^2)\) for dense amplitudes\cite{mahajan2025beyond} to \(O(XNM^2+XRNM)\) after compression, as illustrated in Fig.~\ref{fig:tensors}.
For \(R=O(N)\) and \(M\gg N\), this reduces to \(O(XNM^2)\).

\subsubsection{Sampling of Local Energy Contributions}
We further reduce the cost of energy evaluation by sampling the expensive two body contributions while evaluating inexpensive terms deterministically. This strategy is applicable to arbitrary trial states in AFQMC and is particularly useful when energy evaluation dominates the computational cost. Let \(w_\mu\geq 0\) be the walker weights and
\begin{equation}
    \pi_\mu = \frac{w_\mu}{\sum_{\nu} w_\nu}
\end{equation}
be their normalized values.
For a fixed walker population, the expensive contribution to the  average local energy is
\begin{equation}
  E_2 = \sum_\mu \pi_\mu \sum_{\gamma=1}^{X} e_{\gamma}(\mu),
\end{equation}
where \(e_{\gamma}(\mu)\) is the real part of the expensive two body contribution from Cholesky vector \(\gamma\) for walker \(\mu\). For example, when using a HF determinant trial state, the exchange term given by
\begin{equation}
  e_{\gamma}(\mu) = -\frac{1}{2}\textrm{Re}\sum_{ijpq} L^{\gamma}_{ip}L^{\gamma}_{jq}G^i_q(\mu)G^j_p(\mu),
\end{equation}
is the leading term. For a CISD trial state, \(e_{\gamma}(\mu)\) also includes terms like those shown in Fig.~\ref{fig:tensors}(c,d). The remaining inexpensive one and two body terms are evaluated separately.

\begin{figure}[t]
  \centering
  \includegraphics[width=\columnwidth]{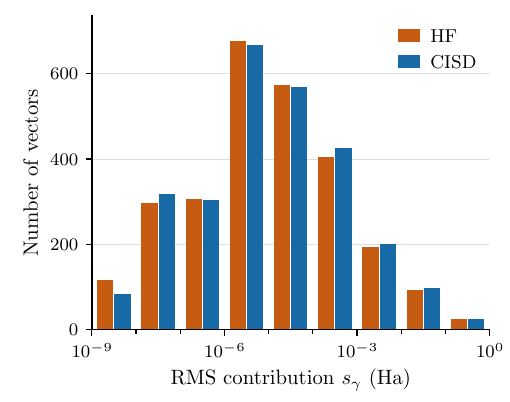}
  \caption{Distribution of Cholesky scores \(s_\gamma\) (see Eq.~\ref{eq:cholesky-rms}) for benzene/cc-pVQZ with HF and CISD trial states. Each pair of bars shows how many Cholesky vectors fall within one decade of \(s_\gamma\). The HF scores include only exchange, while the CISD scores also include singles and doubles contributions. For each trial, the scores are averaged over 5 equilibrated populations of 200 walkers.}
  \label{fig:cholesky-contributions}
\end{figure}

We characterize the magnitudes of the Cholesky contributions by the weighted RMS scores
\begin{equation}
  s_\gamma = \left[\sum_\mu \pi_\mu e_\gamma(\mu)^2\right]^{1/2},
  \label{eq:cholesky-rms}
\end{equation}
evaluated on an equilibrated walker population. Fig.~\ref{fig:cholesky-contributions} shows that these scores span several orders of magnitude for benzene using both HF and CISD trial states. This motivates a semistochastic approach in which contributions with the largest scores are evaluated deterministically and the remainder are sampled.

Similar ideas have been used in different methods in the literature. This semistochastic approach is analogous to that used for the perturbative correction in semistochastic heat bath configuration interaction (SHCI).\cite{ShaHolUmr} It shares the multilevel Monte Carlo principle of allocating computational effort according to variance and cost.\cite{giles2015multilevel} The sampling introduced can also be thought of as stochastic tensor contraction,\cite{sun2026stochastic} since we replace the sum over walker and Cholesky indices by an unbiased importance sampled estimate. Finally, stochastic local energy evaluation has been explored within AFQMC using random linear combinations of Cholesky vectors in the stochastic resolution of identity approach.\cite{lee2020stochastic}

After ordering the Cholesky indices by decreasing \(s_\gamma\), we split them into a deterministic head \(H=\{1,\ldots,X_h\}\) and a sampled tail \(T=\{X_h+1,\ldots,X\}\). The head contribution is
\begin{equation}
  E_2^H = \sum_\mu \pi_\mu \sum_{\gamma\in H} e_\gamma(\mu),
\end{equation}
and is evaluated exactly on every walker. For the tail, we draw \(S\) independent pairs, choosing the walker and Cholesky index independently,
\begin{equation}
  \mu_s \sim q_\mu, \qquad \gamma_s \sim p_\gamma,\quad \gamma_s\in T,
\end{equation}
where \(q_\mu\) and \(p_\gamma\) are normalized over walkers and tail indices, respectively.
We use the estimator
\begin{equation}
  \widehat E_2=E_2^H+\frac{1}{S}\sum_{s=1}^{S}\frac{\pi_{\mu_s} e_{\gamma_s}(\mu_s)}{q_{\mu_s} p_{\gamma_s}}.
\end{equation}
For a given set of walkers, weights, and sampling distributions, we obtain an unbiased estimate, \(\langle\widehat E_2\rangle=E_2\), assuming \(q_\mu p_\gamma>0\) for every tail pair with \(\pi_\mu e_\gamma(\mu)\ne 0\). The variance of this estimator is given by
\begin{equation}
  \mathrm{Var}[\widehat E_2] = \frac{1}{S} \left( \sum_\mu\sum_{\gamma\in T} \frac{\pi_\mu^2 e_\gamma(\mu)^2}{q_\mu p_\gamma} - (E_2^T)^2 \right),
\end{equation}
where \(E_2^T=E_2-E_2^H\) is the tail contribution. Minimizing it with respect to one sampling distribution while holding the other fixed gives the coupled conditions
\begin{equation}
  \begin{split}
    q_\mu &\propto \left( \sum_{\gamma\in T} \frac{\pi_\mu^2 e_\gamma(\mu)^2}{p_\gamma} \right)^{1/2}, \\
    p_\gamma &\propto \left( \sum_\mu \frac{\pi_\mu^2 e_\gamma(\mu)^2}{q_\mu} \right)^{1/2}.
  \end{split}
\end{equation}
For \(q_\mu=\pi_\mu\), the second condition reduces to \(p_\gamma\propto s_\gamma\) for the same population.

Solving the coupled conditions would require evaluating all tail contributions, equivalent to the full calculation. In practice, we use inexpensive proxies based on the head contributions and Cholesky scores, given by
 \begin{equation}
   \begin{split}
       q_\mu &\propto \pi_\mu \left( \sum_{\gamma\in H} e_\gamma(\mu)^2 \right)^{1/2}, \\
       p_\gamma &\propto s_\gamma.
   \end{split}\label{eq:distributions}
\end{equation}
The head contribution provides a proxy for the magnitude of each walker's tail contributions. We regularize these distributions to maintain nonzero sampling probabilities and avoid biases, as described in the implementation details below.

During equilibration, we use the simpler distributions
\begin{equation}
  p_\gamma \propto |e_\gamma(\phi_0)|,\qquad q_\mu \propto \pi_\mu,
\end{equation}
where \(\phi_0\) is the initial HF walker.

The head size \(X_h\) and the number of samples \(S\) control the balance between statistical noise and computational cost. We estimate the sampling variance for a series of candidate combinations of \(X_h\) and \(S\) using equilibrated walker populations. The cost is given by the number of walker Cholesky pairs evaluated, \(N_w X_h+S\), where \(N_w\) is the number of walkers. We choose the combination minimizing this cost constrained by an upper bound on the statistical noise introduced by sampling. In practice, we set this bound to \(35\%\) of the standard deviation of the block energies.

\subsection{Implementation details}
We now describe several implementation details of AFQMC/CISD and AFQMC/PTCCSD.
\begin{itemize}
  \item \textit{Details of energy sampling}\\
  We obtain the scores \(s_\gamma\) by averaging over five equilibrated walker population snapshots.
  The approximate distributions in Eq.~\ref{eq:distributions} can assign very small probabilities to important contributions, producing large importance weights.
  To limit these weights, we add small regularization terms to the sampling distributions as
   \begin{equation}
     \begin{split}
         q_\mu &= \alpha\pi_\mu + (1-\alpha) \frac{\pi_\mu\left(\sum_{\gamma\in H}e_{\gamma}(\mu)^2\right)^{1/2}}{\sum_\nu \pi_\nu\left(\sum_{\gamma\in H}e_{\gamma}(\nu)^2\right)^{1/2}},\\
         p_{\gamma} &= \frac{\beta}{|T|} + (1-\beta) \frac{s_{\gamma}}{\sum_{\gamma'\in T} s_{\gamma'}},
     \end{split}
  \end{equation}
  where \(\alpha=0.1\) and \(\beta=0.01\) in our calculations.
  For walkers with nonzero weight, these mixtures ensure \(\pi_\mu/q_\mu\leq 1/\alpha\) and \(1/p_\gamma\leq |T|/\beta\), without changing the expectation of the sampling estimator.

  \item \textit{Mixed precision}\\
  For doubles amplitudes compression, we store the retained eigenvalues in double precision and the eigenvectors in single precision.
  This halves the storage required for the eigenvectors, which dominate the memory footprint of the compressed amplitudes. In our tests, we find that this mixed precision approach has a negligible impact on the accuracy of the computed energies.

  \item \textit{Memory usage}\\
  The main persistent arrays are the Hamiltonian Cholesky vectors and the trial amplitudes.
  The Cholesky vectors require \(O(XM^2)\) storage, while compression reduces the doubles storage from \(O(N^2M^2)\) to \(O(RNM)\).
  The latter becomes \(O(N^2M)\) when \(R=O(N)\).
  Intermediate arrays constructed during energy evaluation also contribute to the peak memory usage.
  Processing walkers and Cholesky vectors in batches controls this temporary storage, allowing a tradeoff between memory use and computational efficiency.
  Local energy sampling reduces the memory usage further by limiting the expensive Cholesky dependent intermediates to the exact head and sampled pairs.

  \item \textit{Multi-GPU implementation}\\
  We use JAX sharding to distribute walkers and Hamiltonian Cholesky vectors across multiple GPUs on a single node.\cite{jax2018github}
  Global local energy sampling can require gathering large Cholesky arrays and walker intermediates across devices.
  We reduce this communication by sampling walker and Cholesky indices from the data stored locally on each GPU.
  The sampling probabilities are based on each device's local data.

  \item \textit{Unrestricted references}\\
  The code supports coupled cluster states based on both restricted and unrestricted HF references.
  For an unrestricted reference, we arrange the doubles matrix in spin blocks,
  \begin{equation}
     K = \begin{pmatrix}
      K^{\alpha\alpha} & K^{\alpha\beta} \\
      (K^{\alpha\beta})^T & K^{\beta\beta}
     \end{pmatrix},
  \end{equation}
  where the two block rows and columns correspond to \(\alpha\) and \(\beta\) occupied-virtual pairs.
  For compression, we diagonalize the combined matrix, so a retained eigenmode can contain components from both spin sectors.
  For large matrices, Lanczos iterations allow us to obtain the eigenpairs with the largest \(|\lambda_r|\) without computing the full eigendecomposition.
\end{itemize}

\section{Illustrative examples}\label{sec:illustrative_examples}
We now present several numerical examples to illustrate the performance of the methods described above.
We distinguish restricted and unrestricted trial states according to the HF reference and associated amplitudes used to construct the guiding state and energy estimator.
We use the labels AFQMC/CISD and AFQMC/PTCCSD for both reference types and specify the choice for each application.
All calculations use restricted Slater determinant walkers, irrespective of the trial reference.
Unless stated otherwise, AFQMC/PTCCSD uses a CISD guiding state for importance sampling and the phaseless constraint, and the perturbative CCSD estimator for energy evaluation.

We used PySCF\cite{sun2018pyscf} for the quantum chemistry calculations and to generate the integrals and trial states for AFQMC.
The AFQMC calculations were performed using our code, \texttt{trot},\cite{trot_code} which is part of PySCF forge.
All AFQMC calculations used a time step of \(\delta\tau = 0.005\) a.u.
Unless stated otherwise, the two-electron integrals were factorized by Cholesky decomposition with a threshold of \(10^{-5}\). We employ the frozen core approximation throughout, excluding core orbitals,  \ce{He} cores for first row elements and \ce{Ne} cores for second row elements, from the correlation treatment.

\subsection{Size extensivity}
\begin{figure*}[t]
  \centering
  \includegraphics[width=\textwidth]{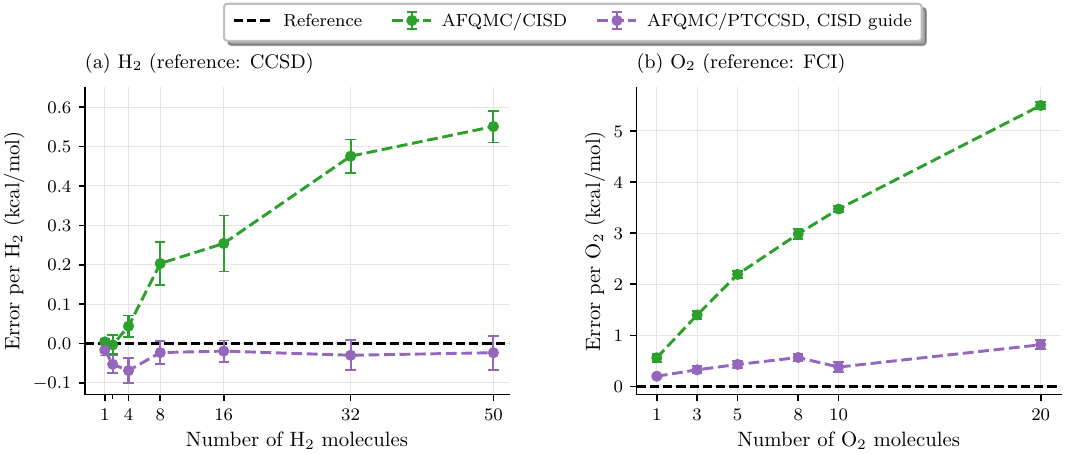}
  \caption{Energy error per molecule (kcal/mol) for well-separated copies of (a) \(\mathrm{H}_2\), relative to CCSD, and (b) \(\mathrm{O}_2\), relative to the sum of monomer FCI energies, in the STO-6G basis. Both AFQMC methods use CISD guides.}
  \label{fig:size-extensivity}
\end{figure*}
Size extensivity is important for applications to large systems.
AFQMC is size extensive in the \(\delta\tau\to 0\) and infinite walker population limits if the trial state is product separable.\cite{lee2022twenty}
CISD trial states lack this product structure, so AFQMC/CISD is not generally size extensive.
Nevertheless, Ref.~\citenum{mahajan2025beyond} found relatively small size consistency errors for moderately sized systems.

Ref.~\citenum{zhang2026size} introduced an energy estimator based on a perturbative expansion of the CCSD energy expression (Eq.~\ref{eq:afqmc_ptccsd}).
This expression is additive for noninteracting fragments when the AFQMC state and reference determinant factorize and the cluster operator is a sum of fragment cluster operators.
A product separable guiding state preserves the required factorization of the sampled AFQMC state in the limits above. Ref.~\citenum{zhang2026size} used HF guides for this purpose.
Although this construction is formally size extensive, using an HF guide for the phaseless approximation can give larger errors than AFQMC/CISD.

Here, we retain a CISD guiding state for importance sampling and the phaseless constraint while using the perturbative CCSD energy estimator to reduce size extensivity errors. This approach aims to balance the accuracy of AFQMC/CISD with the improved size extensivity afforded by the perturbative CCSD energy estimator. Because the CISD guide is not product separable, this combination does not guarantee exact size extensivity.
Figure~\ref{fig:size-extensivity} illustrates its performance for well-separated copies of \ce{H2} and \ce{O2}, using restricted and unrestricted trial references, respectively.
For both systems, the size dependence of the energy error per molecule is substantially reduced compared with AFQMC/CISD.
For \ce{H2}, this error is approximately constant over the sizes studied.
For \ce{O2}, we see a small increase in errors, consistent with the lack of product separability of the CISD guide.

\subsection{Scaling with system and basis set size}
\begin{figure*}[t]
	\centering
	\includegraphics[width=\textwidth]{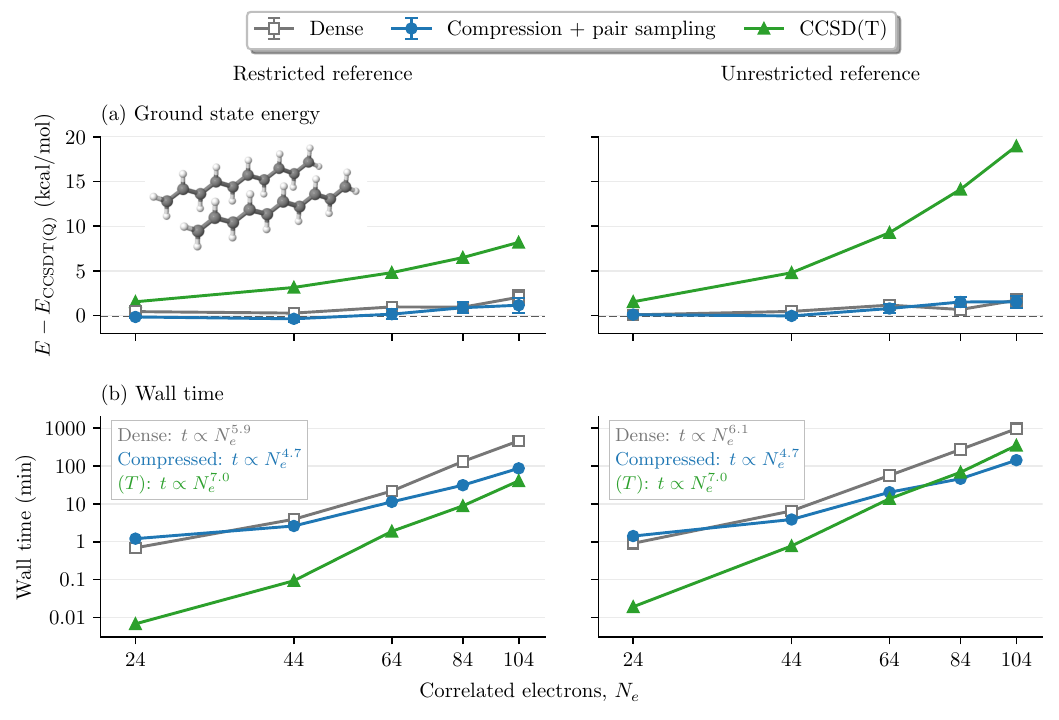}
	\caption{Accuracy and timing for polyene dimers \((\mathrm{C}_n\mathrm{H}_{n+2})_2\) in the cc-pVDZ basis, using restricted references (left) and unrestricted references (right). The inset shows the \((\mathrm{C}_{10}\mathrm{H}_{12})_2\) dimer. The \(x\) axis gives the number of correlated electrons, \(N_e\), in the dimer. (a) Total energy errors relative to CCSDT(Q) for CCSD(T) and AFQMC/PTCCSD with CISD guides, using dense tensors or compression at \(\epsilon=0.01\) with pair sampling. (b) AFQMC wall times on one H100 PCIe GPU, with production times normalized to a total energy stochastic error of \(0.5\) kcal/mol and fixed run overhead retained. CPU trial preparation is excluded. Green triangles show measured \((T)\) correction times on 64 Ice Lake CPU cores, excluding CCSD. All scaling fits exclude the smallest system; AFQMC fits also exclude fixed overhead.}
	\label{fig:polyene}
\end{figure*}
We first consider the effect of compression and local energy sampling on the computational cost scaling of AFQMC. Figure~\ref{fig:polyene} shows the accuracy and wall times for AFQMC/PTCCSD and CCSD(T) calculations on polyene dimers of increasing size, using restricted and unrestricted references. We use the CCSDT(Q) ground state reference energies reported in Ref.~\citenum{jin2026high} and the same geometries, originally reported in Ref.~\citenum{fishman2025another}. The compressed calculations use a doubles amplitude compression threshold of \(\epsilon=0.01\) together with local energy sampling.

For all polyene dimers considered, the differences in the computed energies between the compressed and sampled AFQMC approach
and the reference dense results are below 1 kcal/mol. The deviations of CCSD(T) from the CCSDT(Q) reference energies grow with system size and are considerably larger for UCCSD(T) than for RCCSD(T). AFQMC/PTCCSD energies are closer to the reference values for all systems; their errors also tend to increase with system size, but remain much smaller than those of CCSD(T). Interestingly, AFQMC energies show little difference between restricted and unrestricted references. We attribute this reduced sensitivity largely to the spin projection afforded by the closed shell walkers in AFQMC.

Panel (b) shows AFQMC wall times and the times for the perturbative triples \((T)\) step of CCSD(T), along with scaling fits to the largest four systems. The AFQMC calculations were performed on one NVIDIA H100 PCIe GPU using \texttt{trot}, while the triples corrections were evaluated on 64 Ice Lake CPU cores using PySCF. AFQMC wall times depend strongly on the desired statistical error, so we normalize production times to a total energy stochastic error of 0.5 kcal/mol to compare practical costs at a common precision. The plotted times exclude trial preparation. Although the different hardware and chosen statistical precision affect comparisons of absolute timings, the scaling with system size is invariant and is informative regardless.

The coupled cluster perturbative triples correction shows the expected \(O(N^7)\) scaling for both restricted and unrestricted references. Unrestricted calculations are considerably more expensive, with the triples step taking about \(8.6\) times as long as its restricted counterpart for the largest system. Dense AFQMC/PTCCSD, without local energy sampling, has fitted exponents of \(5.9\) and \(6.1\) for restricted and unrestricted references, respectively, close to the expected \(O(N^6)\) scaling. While the cost per energy sample is \(O(N^5)\), roughly linear growth of the energy variance with system size leads to an overall \(O(N^6)\) cost at fixed statistical error, assuming comparable autocorrelation times. Ref.~\citenum{zhang2026size} identified terms in the PTCCSD energy expression that contribute quadratically growing variance. Our timing fits do not suggest that these contributions dominate for the system sizes studied here, likely because of a small prefactor.

With doubles amplitude compression and local energy sampling, the fitted scaling is reduced to \(N_e^{4.7}\) for both reference types. This empirical scaling is close to the \(O(N^5)\) cost expected from doubles amplitude compression alone under the same variance assumption, while local energy sampling further reduces the work required for energy evaluation. Together, compression and sampling give a \(7\)-fold reduction in wall time relative to the dense implementation for the largest system with an unrestricted reference. Unrestricted references are also more expensive in AFQMC, but the difference is much smaller than for the triples correction and remains below a factor of two for all compressed and sampled calculations. At the chosen statistical precision, compressed and sampled AFQMC/PTCCSD becomes faster than the unrestricted \((T)\) step at \((\mathrm{C}_8\mathrm{H}_{10})_2\).

\begin{figure*}[t]
  \centering
  \includegraphics[width=\textwidth]{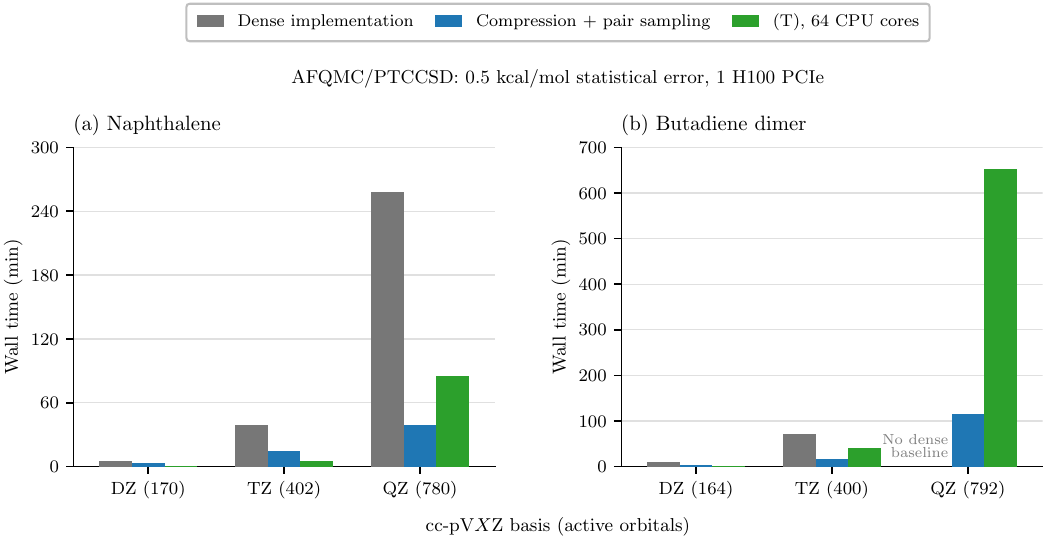}
  \caption{Wall times for (a) naphthalene using restricted references and (b) the butadiene dimer using unrestricted references in the cc-pV$X$Z bases. Parentheses give active orbital counts; the panels use different vertical scales. AFQMC/PTCCSD uses CISD and UCISD guides, respectively, on one H100 PCIe GPU. Compressed runs use \(\epsilon=0.01\) and pair sampling. AFQMC production times are normalized to a total energy stochastic error of \(0.5\) kcal/mol, with fixed run overhead retained and shared trial preparation excluded. Green bars show only the \((T)\) correction time on 64 Ice Lake CPU cores, excluding CCSD. No dense QZ timing is available for butadiene because of memory limitations.}
  \label{fig:basis-timing}
\end{figure*}

To better understand the benefits of local energy sampling as the basis size increases, Fig.~\ref{fig:basis-timing} compares wall times for naphthalene and the butadiene dimer in the cc-pV\(X\)Z (\(X=\mathrm{D},\mathrm{T},\mathrm{Q}\)) basis sets. We use the same hardware and statistical error target as in the polyene comparison. The naphthalene calculations use restricted references for both CCSD(T) and AFQMC/PTCCSD. In the DZ basis, the triples correction is about \(23\)--\(42\) times faster than the two AFQMC variants, but its steeper scaling with the number of virtual orbitals, \(O(N_v^4)\), leads to a reversal in the QZ basis. For this basis, with 48 electrons correlated in 780 orbitals, the triples step takes about \(2\) times as long as compressed and sampled AFQMC/PTCCSD. The benefit of compression and sampling over dense AFQMC also grows with basis size: from DZ to TZ, the dense wall time increases by a factor of \(7\), compared with \(4.5\) for compression and sampling.

For the butadiene dimer, we use an unrestricted reference, and the timing differences are even more pronounced. The triples correction is again much faster than both AFQMC variants in the DZ basis, whereas in the QZ basis, with 44 electrons correlated in 792 orbitals, it takes about \(5.6\) times as long as compressed and sampled AFQMC/PTCCSD. We were unable to perform the dense QZ calculation because of memory constraints on a single GPU. Compression and pair sampling made this calculation feasible, highlighting their benefits for memory usage as well as computational cost.

\subsection{Effect of eigenmode compression}
\begin{figure*}[t]
  \centering
  \includegraphics[width=\textwidth]{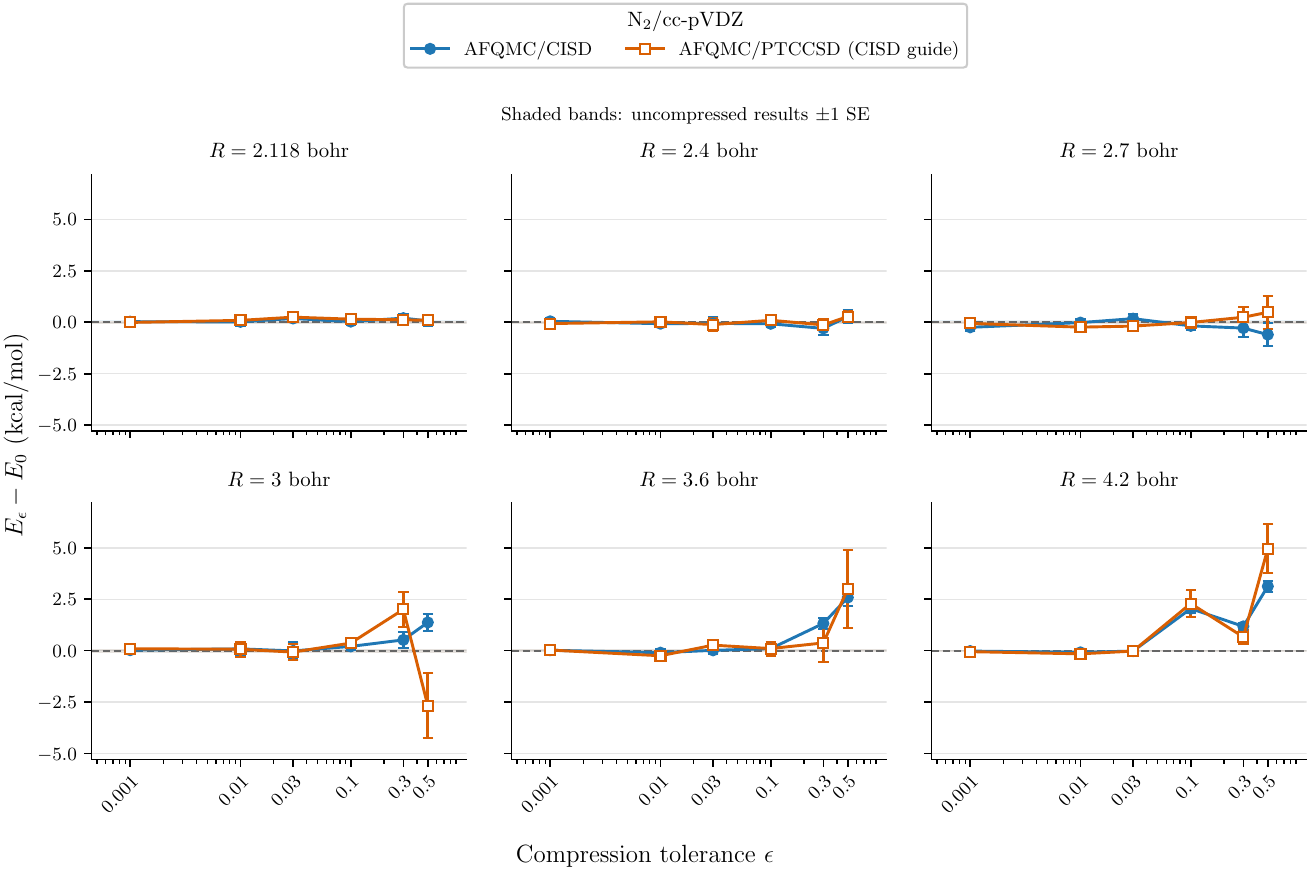}
  \caption{Effect of eigenmode compression on AFQMC/CISD and AFQMC/PTCCSD with a CISD guide for N$_2$/cc-pVDZ at six bond lengths, using unrestricted references. Each energy is relative to the same method's uncompressed result at that bond length.}
  \label{fig:n2-epsilon}
\end{figure*}

\begin{table}[t]
\centering
\small
\setlength{\tabcolsep}{7pt}
\begin{tabular}{ccccc}
\hline
 & \multicolumn{2}{c}{AFQMC/CISD} & \multicolumn{2}{c}{AFQMC/PTCCSD} \\
\cline{2-3}\cline{4-5}
$\epsilon$ & $R_{\mathrm{std}}$ & $N_{>2\sigma}$ & $R_{\mathrm{std}}$ & $N_{>2\sigma}$ \\
\hline
0.001 & 0.78 & 0 & 0.78 & 0 \\
0.01  & 0.84 & 0 & 0.88 & 0 \\
0.1   & 0.91 & 1 & 0.93 & 1 \\
0.5   & 5.06 & 8 & 1.49 & 4 \\
\hline
\end{tabular}
\caption{Compression effects for the 17 W4-17 multireference molecules in the cc-pVTZ basis. Both AFQMC methods use a CISD guide. $R_{\mathrm{std}}$ is the dimensionless RMS energy difference normalized by the combined stochastic error [Eq.~\ref{eq:rstd}]. $N_{>2\sigma}$ counts molecules with $|E_{m,\epsilon}-E_{m,0}|>2\sqrt{s_{m,\epsilon}^2+s_{m,0}^2}$. With independent Gaussian statistical noise alone, the central 95\% range of $R_{\mathrm{std}}$ is approximately 0.67--1.33, and the expected count is about 0.8 out of 17. Stochastic errors are below 0.3 kcal/mol except for three AFQMC/PTCCSD results at $\epsilon=0.5$, which range from 0.33 to 0.63 kcal/mol.}
\label{tab:w4-mr-compression-rms}
\end{table}

We assess the effect of eigenmode compression by comparing AFQMC energies with the corresponding uncompressed results. Table~\ref{tab:w4-mr-compression-rms} summarizes these differences for the 17 multireference molecules in the MR subset of W4-17, using unrestricted references and the cc-pVTZ basis. To account for the statistical uncertainties, we report the standardized RMS difference over the \(M=17\) molecules,
\begin{equation}
  R_{\mathrm{std}}(\epsilon)
  = \left[\frac{1}{M}\sum_{m=1}^{M}
      \frac{\left(E_{m,\epsilon}-E_{m,0}\right)^2}
      {s_{m,\epsilon}^{2}+s_{m,0}^{2}}\right]^{1/2},\label{eq:rstd}
\end{equation}
where \(E_{m,\epsilon}\) is the energy of molecule \(m\) and \(s_{m,\epsilon}\) its stochastic error, with \(\epsilon=0\) denoting an independent uncompressed calculation. We also report \(N_{>2\sigma}\), the number of molecules whose energy differences exceed twice their combined stochastic error. At \(\epsilon=0.001\), \(0.01\), and \(0.1\), the overall differences are consistent with statistical noise, and at most one of the 17 molecules exceeds this threshold for either method. At \(\epsilon=0.5\), the count increases to eight for AFQMC/CISD and four for AFQMC/PTCCSD, and both methods show significant overall departures from the uncompressed results.

Figure~\ref{fig:n2-epsilon} shows the dependence on compression tolerance along the N$_2$ dissociation curve, using unrestricted references at all bond lengths. This system allows us to assess the effect of compression as the strength of electronic correlation changes. For the tested tolerances \(\epsilon<0.1\), both methods give energies statistically consistent with their uncompressed results at every bond length. At \(R=4.2\) bohr, deviations become apparent for \(\epsilon\geq0.1\). The greater sensitivity to compression at stretched geometries is consistent with their increasing multireference character.

The calculations discussed above use singles and doubles amplitudes from CCSD. We also compared MP2, CC2, and CISD amplitudes for N$_2$ and found that CCSD amplitudes give the most accurate results overall. These comparisons are presented in Appendix~\ref{sec:amplitude_sources}.

\section{Results}\label{sec:results}
\subsection{W4-17 Benchmark Set}

\begin{figure*}
	\centering
	\includegraphics[width=\textwidth]{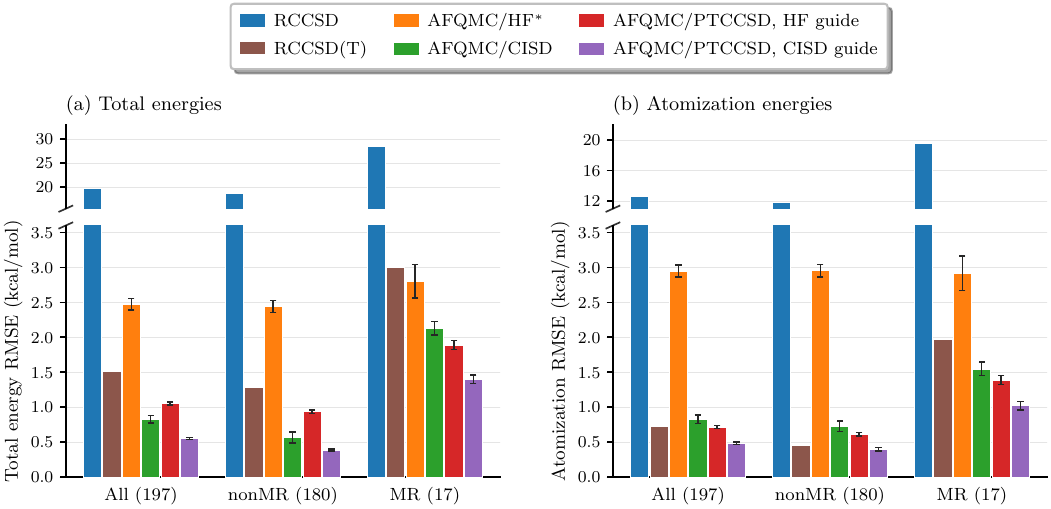}
	\caption{RMSEs (kcal/mol) in (a) molecular total energies and (b) atomization energies for the 197 W4-17 molecules studied here and their nonMR (180) and MR (17) subsets, relative to CCSDT(Q) in cc-pVTZ. AFQMC/HF\(^{*}\) atomization energies combine AFQMC/HF molecular energies with AFQMC/PTCCSD atomic energies from runs with an HF guide. Both panels have broken vertical axes to accommodate the larger RCCSD errors.}
	\label{fig:w4}
\end{figure*}

\begin{table*}[t]
\centering
\small
\setlength{\tabcolsep}{8pt}
\begin{tabular}{lrrrr}
\hline
Method & BDE99 & HAT707 & ISOMER20 & SN13 \\
\hline
RCCSD                      & $6.12$    & $4.57$    & $2.03$    & $1.58$    \\
RCCSD(T)                   & $0.84$    & $0.86$    & $0.67$    & $0.12$    \\
AFQMC/HF$^{*}$             & $3.2(2)$  & $4.0(2)$  & $1.4(5)$  & $1.5(4)$  \\
AFQMC/CISD                 & $0.65(7)$ & $1.0(1)$  & $0.44(8)$ & $0.30(9)$ \\
AFQMC/PTCCSD, HF guide     & $0.75(6)$ & $0.99(6)$ & $0.4(1)$  & $0.35(8)$ \\
AFQMC/PTCCSD, CISD guide   & $0.50(5)$ & $0.66(5)$ & $0.33(7)$ & $0.20(7)$ \\
\hline
\end{tabular}
\caption{Reaction energy RMSEs (kcal/mol) relative to CCSDT(Q) in cc-pVTZ for the BDE99 (bond dissociation), HAT707 (heavy atom transfer), ISOMER20 (isomerization), and SN13 (nucleophilic substitution) subsets of W4.\cite{karton2011w4} AFQMC/HF$^{*}$ combines AFQMC/HF molecular energies with AFQMC/PTCCSD atomic energies from runs with an HF guide.}
\label{tab:w4-reaction-rmse}
\end{table*}
We now benchmark the AFQMC methods on the W4-17 set\cite{karton2017w4} against high level coupled cluster reference data. This dataset contains 200 small main group molecules, most with predominantly single reference ground states, alongside a subset of 17 molecules with significant multireference character. Ref.~\citenum{lee2022twenty} assessed AFQMC/HF on the W4-11 set and found its accuracy generally between that of CCSD and CCSD(T) for single reference systems. That study also found improved performance over UCCSD(T) in bond breaking tests using unrestricted HF trials. Here, we examine the improvements obtained with CCSD based guiding states and energy estimators.

For all comparisons, we use the CCSDT(Q) energies reported in Ref.~\citenum{semidalas2024w4lambda} in the cc-pVTZ basis. These reference values are available for 197 of the 200 molecules, leaving 180 nonMR and 17 MR molecules in our analysis. While the W4-17 dataset provides CBS estimates, the available CCSDT(Q)/cc-pVTZ data allow us to compare the methods directly in the same basis. Figure~\ref{fig:w4} shows the RMSEs in molecular total energies and atomization energies for the full set of 197 molecules and its nonMR and MR subsets.

The CCSD and CCSD(T) calculations use restricted HF references for both molecules and atoms, including restricted open shell references where needed, we denote these methods RCCSD and RCCSD(T). RCCSD has much larger errors than the other methods considered here for both total and atomization energies. The perturbative triples correction reduces the overall RMSEs by more than an order of magnitude. RCCSD(T) performs particularly well for nonMR molecules, with an atomization energy RMSE of 0.45 kcal/mol, well below the 1 kcal/mol chemical accuracy threshold. For the MR subset, this RMSE increases to about 2 kcal/mol.

For AFQMC, we use restricted references for nonMR closed shell molecules and unrestricted references for open shell and MR molecules. For weakly correlated closed shell systems, we expect little sensitivity to this choice. Our AFQMC/HF results reproduce the trends reported in Ref.~\citenum{lee2022twenty}. AFQMC/HF substantially improves on RCCSD, with molecular total energy errors much closer to those of RCCSD(T). The large atomic energy errors of AFQMC/HF, also noted in that work, can lead to poor atomization energies despite relatively accurate molecular total energies. We therefore use AFQMC/PTCCSD atomic energies from runs with an HF guide to evaluate AFQMC/HF atomization energies, and label this combination AFQMC/HF$^{*}$. With this choice, the atomization energy RMSEs lie between those of RCCSD and RCCSD(T). Interestingly, both the molecular total energy errors and these atomization energy errors change little between the nonMR and MR subsets, highlighting the robustness of AFQMC/HF in this comparison.

For CCSD based molecular AFQMC calculations, we used an amplitude compression threshold of \(\epsilon=0.01\) and local energy sampling, whereas atomic energies were evaluated without compression and local energy sampling. Using the PTCCSD energy estimator with an HF guide substantially reduces both the total and atomization energy RMSEs. AFQMC/CISD also improves on AFQMC/HF. Over the full set, AFQMC/CISD has a lower total energy RMSE than AFQMC/PTCCSD with an HF guide, while the latter gives a slightly lower atomization energy RMSE, suggesting better cancellation of errors. AFQMC/PTCCSD with a CISD guide gives the lowest overall RMSEs for both observables, with an atomization energy RMSE of \(0.48(2)\) kcal/mol over all 197 molecules and \(1.02(6)\) kcal/mol for the MR subset, within the chemical accuracy threshold. The CISD guided AFQMC calculations for all 197 molecules and their atomic references required approximately 16 H100 GPU hours, excluding trial preparation. Both AFQMC/CISD and AFQMC/PTCCSD energies were evaluated along the same trajectories.

Table~\ref{tab:w4-reaction-rmse} summarizes reaction energy RMSEs for the four W4 subsets, evaluated from the same molecular and atomic energies. The trends are similar to those for atomization energies: AFQMC/PTCCSD with a CISD guide gives the lowest observed RMSEs for bond dissociation, heavy atom transfer, and isomerization. For nucleophilic substitution (SN13), RCCSD(T) has an RMSE of 0.12 kcal/mol, compared with \(0.20(7)\) kcal/mol for AFQMC/PTCCSD with a CISD guide. Statistical noise contributes substantially on this scale: the RMS of the individual AFQMC reaction stochastic errors is 0.17 kcal/mol, comparable to the observed RMSE.

\begin{table*}[t]
\centering
\small
\setlength{\tabcolsep}{5pt}
\begin{tabular}{ccccccccc}
\hline
 & \multicolumn{4}{c}{\shortstack{AFQMC/PTCCSD\\FNO occupation cutoff}} & \multicolumn{2}{c}{CC (STC)} & \multicolumn{2}{c}{Literature} \\
\cline{2-5}\cline{6-7}\cline{8-9}
 & \multicolumn{3}{c}{DZ} & TZ & \multicolumn{2}{c}{DZ} & \multicolumn{2}{c}{Composite CBS} \\
\cline{2-4}\cline{5-5}\cline{6-7}\cline{8-9}
Isomer $i$ & 0.03 & 0.01 & 0.003 & 0.03 & CCSD & CCSD(T) & C60ISO\cite{sure2017comprehensive} & C60iso-17\cite{reimann2026revisiting} \\
\hline
 & \multicolumn{4}{c}{R-FNO} & \multicolumn{4}{c}{} \\
2   & $39(1)$  & $37.8(8)$  & $38.6(9)$  & $38(1)$ & $40.2$  & $37.7(1)$  & $37.4$  & $37.4$ \\
195 & $136(1)$ & $135.3(9)$ & $138.5(9)$ & ---         & $154.4$ & $134.0(1)$ & $142.2$ & $130.6$ \\
\hline
 & \multicolumn{4}{c}{U-FNO} & \multicolumn{4}{c}{} \\
2   & $37(2)$  & $36.6(9)$ & $38(1)$  & --- & & & & \\
195 & $135(2)$ & $133(1)$  & $133(1)$ & --- & & &  &  \\
\hline
\end{tabular}
\caption{Relative energies of \ce{C60} isomers, $E_i-E_1$, in kcal/mol, using cc-pVDZ (DZ) and cc-pVTZ (TZ). AFQMC/PTCCSD results are grouped by restricted (R-FNO) and unrestricted (U-FNO) trial references and use eigenmode compression tolerance $\epsilon=0.1$. The stochastic tensor contraction (STC) CC calculations use restricted references and the full virtual space. Literature values are composite estimates of the complete basis set limit: C60ISO uses DLPNO-CCSD(T), while C60iso-17 uses an explicitly correlated CC treatment with core, basis, PNO, and estimated post-CCSD(T) corrections.}
\label{tab:c60-fno}
\end{table*}

\subsection{\texorpdfstring{\ce{C60}}{C60}}
\begin{figure}[t]
\centering
\includegraphics[width=\linewidth]{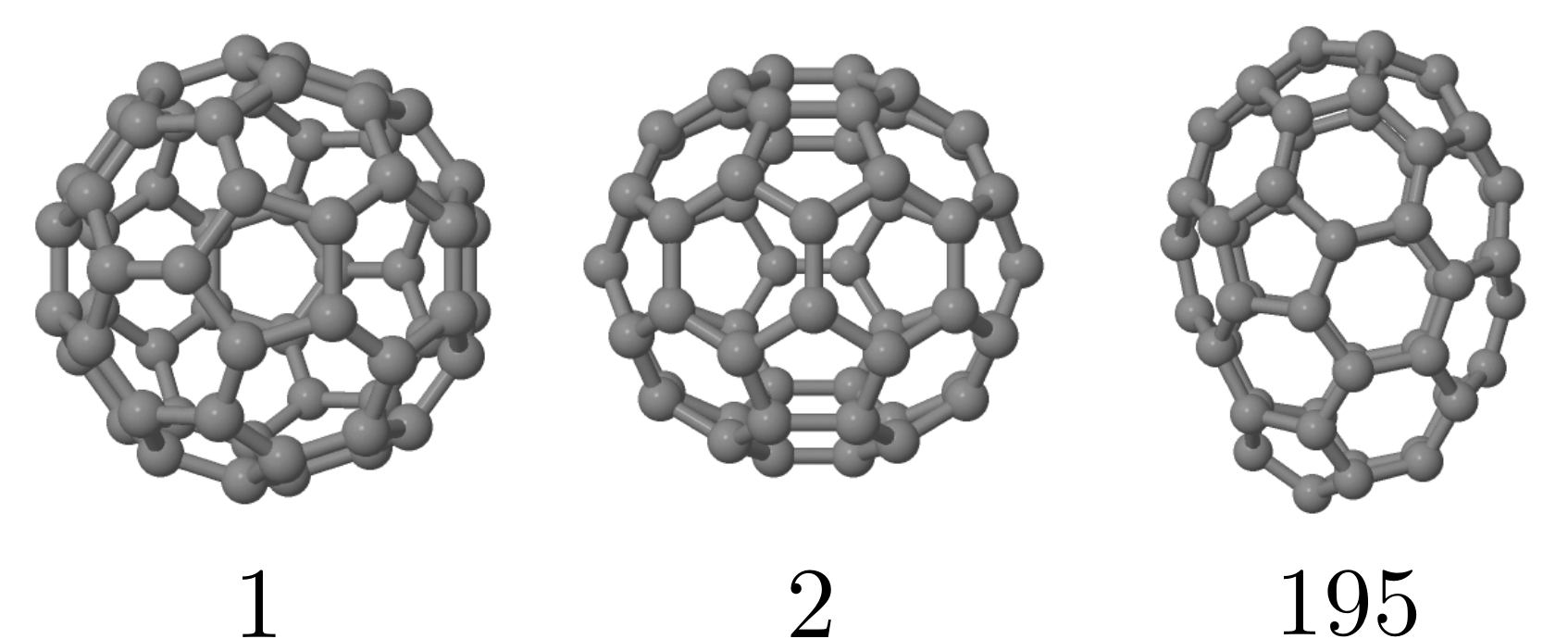}
\caption{Geometries of \ce{C60} isomers 1, 2, and 195 studied in this work. The structures are taken from Ref.~\citenum{sure2017comprehensive}.}
\label{fig:c60-isomers}
\end{figure}

In this section, we use AFQMC/PTCCSD to calculate the relative energies of \ce{C60} isomers. Ref.~\citenum{sure2017comprehensive} reported isomerization energies as part of the C60ISO benchmark set using DLPNO-CCSD(T). Reimann and Kaupp\cite{reimann2026revisiting} recently revisited these data using an explicitly correlated local coupled cluster composite approach and found discrepancies exceeding 10 kcal/mol. Here, we provide an independent assessment of the energies of isomers 2 and 195 relative to isomer 1, following the numbering in Ref.~\citenum{reimann2026revisiting}. The structures of these isomers are shown in Fig.~\ref{fig:c60-isomers}. These isomers are expected to have largely single reference character, despite the presence of lower energy spin symmetry broken HF solutions for all three. Generating CCSD trial states is challenging in the cc-pVTZ basis, where 240 electrons are correlated in 1740 orbitals. We therefore employ frozen natural orbital CCSD trial states, applying the FNO truncation only to the trial while correlating the full active orbital space in AFQMC.

We first examine the FNO cutoff dependence in the smaller cc-pVDZ basis, with 780 active orbitals. Table~\ref{tab:c60-fno} compares results obtained with restricted (R-FNO) and unrestricted (U-FNO) trial references. For both isomers and reference types, the relative energies vary by at most a few kcal/mol as the cutoff is tightened from 0.03 to 0.003. The R-FNO and U-FNO results agree at the present statistical precision for isomer 2. For isomer 195, the unrestricted results are consistently lower, with the clearest separation at the tightest cutoff. We expect unrestricted references with restricted walkers to provide more accurate AFQMC results here, particularly for isomer 195, whose unrestricted reference shows greater spin contamination. This expectation is consistent with the comparison to CCSD(T) in the same basis, which we evaluated using restricted references and the stochastic tensor contraction (STC) method of Ref.~\citenum{sun2026stochastic}. For isomer 195, the triples correction is substantial, lowering the CCSD isomerization energy by about 20 kcal/mol.

The weak dependence on the FNO cutoff and trial reference for isomer 2 motivates using R-FNO trials at the loosest cutoff, 0.03, for calculations on isomers 1 and 2 in the larger TZ basis. We did not pursue isomer 195 in TZ because of the higher cost of the unrestricted trials favored by the DZ comparison. Using density fitting, we obtain a relative energy of \(37.7(12)\) kcal/mol for isomer 2, in good agreement with the DZ results and the literature values listed in Table~\ref{tab:c60-fno}. Each isomer calculation required about two days on four H200 GPUs, demonstrating the scalability of the approach.

The small DZ to TZ change for isomer 2 motivates a comparison of the DZ results for isomer 195 with the literature CBS estimates. The original C60ISO value of 142.18 kcal/mol was revised to 130.64 kcal/mol in C60iso-17.\cite{reimann2026revisiting} Our U-FNO AFQMC/PTCCSD result of \(133(1)\) kcal/mol at the tightest cutoff and restricted CCSD(T) result of \(134.0(1)\) kcal/mol are both substantially closer to the revised value. The newer reference includes estimated post-CCSD(T) contributions obtained using a continued fraction formula. The U-FNO AFQMC estimate is nominally closer to this reference than CCSD(T), but the statistical and basis set uncertainties prevent a conclusive assessment of this difference.

\section{Conclusion}\label{sec:conclusion}
We have presented two strategies that reduce the cost of AFQMC calculations with CCSD based trial states and make larger systems accessible. Compressing the doubles amplitudes reduces the per sample cost and memory requirements, while sampling local energy contributions further reduces the computational prefactor. We also combine a CISD guiding wave function with the perturbative CCSD energy estimator to mitigate the size extensivity errors of our previous approach based on truncating the CCSD wave function.

We demonstrated the accuracy and black box character of this approach on 197 molecules from the W4-17 thermochemistry benchmark set. In the cc-pVTZ basis, AFQMC/PTCCSD with a CISD guide achieves an overall atomization energy RMSE of \(0.48\) kcal/mol and lower overall RMSEs than CCSD(T) for both total and atomization energies, with particularly marked improvements for the multireference subset. Calculations on \ce{C60} isomers further demonstrate the scalability of the approach to 240 electrons correlated in 1740 orbitals.

Building on these main group benchmarks, we plan to apply the approach to systems containing transition metals, where the electronic structure is often more complex and multireference character more pronounced. We also aim to develop efficient methods for calculating gradients and response properties in large systems,\cite{mahajan2023response} enabling the generation of training data for machine learning potentials. The accuracy of CCSD based trial states also motivates exploring other ways to use them in AFQMC, including stochastic evaluation of their overlaps.\cite{xiao2025implementing} With stochastic sampling, it is also convenient and efficient to impose symmetry projection in the trial state,~\cite{lu2026auxiliary} which can lead to further accuracy improvement in multi-reference systems.

\section*{Acknowledgements}
A.M. and D.R.R. thank Hung Vuong and Richard Friesner for useful discussions. Some of the calculations were performed on the Delta system at the National Center for Supercomputing Applications through allocation CHE230028 from the Advanced Cyberinfrastructure Coordination Ecosystem: Services and Support (ACCESS) program, which is supported by National Science Foundation grants \#2138259, \#2138286, \#2138307, \#2137603, and \#2138296. S.S. was supported by the DOE grant DE-SC0025943. During the early stages of this work, A.M. and D.R.R. were partially supported by the Air Force Office of Scientific Research (AFOSR) under MURI grant number FA9550-25-1-0288. The Flatiron Institute is a division of the Simons Foundation.

\section*{Data availability}
Numerical data for the figures and tables, example input scripts, and selected output files are available at \href{https://github.com/ankit76/afqmc_pair_sampling_data}{\nolinkurl{github.com/ankit76/afqmc_pair_sampling_data}}.

\bibliography{ref}

\appendix
\section{Effect of Amplitude Sources on AFQMC}\label{sec:amplitude_sources}
\begin{figure}[htbp]
  \centering
  \includegraphics[width=\columnwidth]{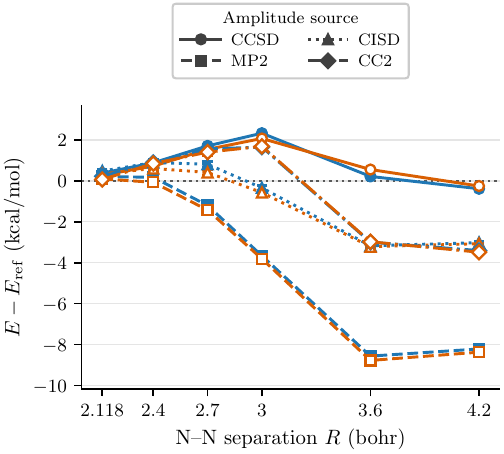}
  \caption{Ground state energy errors along the \ce{N2} dissociation curve in the cc-pVDZ basis for different amplitude sources, using unrestricted references and uncompressed amplitudes (\(\epsilon=0\)). Both AFQMC estimators use the corresponding CISD guide for propagation. Marker shapes and line styles indicate the amplitude source; filled blue and hollow orange markers denote AFQMC/CISD and AFQMC/PTCCSD, respectively.}
  \label{fig:n2-amplitude-sources}
\end{figure}

We examine how the source of the singles and doubles amplitudes affects AFQMC energies along the \ce{N2} dissociation curve. Figure~\ref{fig:n2-amplitude-sources} compares amplitudes from MP2, CC2,\cite{christiansen1995cc2} CISD, and CCSD calculations in the cc-pVDZ basis. The errors were calculated with respect to exact energies reported in Ref.~\citenum{chan2004state}. All four sources use the same unrestricted HF reference at each geometry, and the amplitudes are uncompressed (\(\epsilon=0\)). Both AFQMC estimators use the CISD guide associated with each amplitude source. For CISD, connected amplitudes for the PTCCSD estimator are extracted from the optimized CI coefficients.

All four amplitude sources give comparable accuracy for bond lengths below \(2.7\) bohr, while their differences become more pronounced as the bond is stretched. Although MP2 and CC2 amplitudes are cheaper to generate, they give larger AFQMC errors than CCSD amplitudes at the two largest separations. CISD-derived amplitudes also give larger errors there. AFQMC/CISD and AFQMC/PTCCSD closely track one another for each amplitude source. Overall, CCSD amplitudes provide the most reliable results across the dissociation curve.

\end{document}